\documentclass[
]{ceurart}

\usepackage{listings}
\usepackage{float}
\begin{document}

\copyrightyear{2026}
\copyrightclause{Copyright for this paper by its authors.
  Use permitted under Creative Commons License Attribution 4.0
  International (CC BY 4.0).}

\conference{ITADATA-WS 2026: The 5$^{\text{th}}$ Italian Conference on Big Data and Data Science -- Workshops, November 10--12, 2026, Bari, Italy}

\title{Streaming ChaNGa Simulation Output to VisIVO and ParaView: Costs and Benefits of an In-situ Pipeline}

\author[1]{Nicola Tuccari}[%
orcid=0009-0004-7802-2602,
email=nicola.tuccari@inaf.it,
]
\cormark[1]
\fnmark[1]

\author[1]{Eva Sciacca}[%
orcid=0000-0002-5574-2787,
email=eva.sciacca@inaf.it,
]
\fnmark[1]
\address[1]{INAF Astrophysical Observatory of Catania, Catania, Italy}

\author[2,3]{Yolanda Becerra}[%
orcid=0000-0003-2357-7796,
email=yolanda.becerra@bsc.es
]
\fnmark[1]
\address[2]{Barcelona Supercomputing Center, Barcelona, Spain}
\address[3]{Universitat Politècnica de Catalunya - Barcelonatech}
\author[2]{Enric Sosa Cintero}[%
orcid=0009-0004-0083-4627,
email=enric.sosacintero@bsc.es
]
\fnmark[1]
\fnmark[1]
%\cortext[1]{Corresponding author.}
\fntext[1]{These authors contributed equally.}

\begin{abstract}
Modern Astronomy \& Cosmology (A\&C) simulations generate increasingly large volumes of data, which challenge traditional workflows in which simulation output is first written to storage and analyzed afterwards.

In-situ and in-transit approaches offer an alternative: data are analyzed and visualized while the simulation is still running, reducing the dependence on intermediate storage. In this work, we extend our previous integration of the Hecuba framework with the VisIVO and ParaView visualization tools.

Hecuba’s C++ API now provides full streaming support through Apache Kafka, allowing simulation data to be transferred directly to visualization applications. We updated the VisIVO integration to retrieve streamed data directly into memory, so that users can define visualization pipelines with the VisIVO Library, and we evaluated the ParaView plugin for interactive visualization of data received through Hecuba on larger datasets. Preliminary experiments on MareNostrum 5 with datasets of up to 150 million particles show that streaming reduces data-access time by up to 36.4\% for VisIVO and by about 81\% for ParaView with respect to file-based access. In our experiments the producer reads the data from a Tipsy file, a cost that would not be present in a production run where the simulation itself produces the data.

\end{abstract}


\maketitle

\section{Introduction}

Modern astrophysical simulations running on high-performance computing (HPC) systems can produce data volumes reaching the petabyte scale.  As simulations grow in size and resolution, storing all their outputs and analysing them afterwards becomes increasingly expensive \cite{hey2009the}. In traditional workflows, simulation data is first written to disk and then read back by analysis or visualization tools, which is an approach that may create significant I/O overhead.

In-situ and in-transit visualization are well-established approaches to address these challenges, enabling data analysis and visualization while the simulation is still running. In-situ processing takes place close to the simulation, whereas in-transit processing uses separate resources for analysis and visualization \cite{moreland2011examples}. Both approaches reduce the amount of data stored on disk and allow users to inspect results before finishing the simulation execution.

Hecuba supports these approaches by exposing simulation data through a Key-Value data model \cite{cattell}. Data can be shared with external applications without relying solely on intermediate files, so partial results can be transferred and processed before the full dataset has been generated. Hecuba offers two access paths: persistent storage in the NoSQL database Apache Cassandra, and data streams through Apache Kafka. 

In our previous work \cite{HPV25}, we presented the first integration of Hecuba with the ChaNGa cosmological simulation code and explored the visualization of ChaNGa particle data using ParaView and VisIVO. In a subsequent work \cite{tuccari2025exascaleinsituvisualizationastronomy}, we introduced new VisIVO implementations providing full support for Hecuba, together with preliminary performance results obtained with a small code acting as data producer. These studies showed that Hecuba can act as an intermediate layer between the simulation code and the visualization tools.

This paper extends our previously mentioned works by focusing on the use of Hecuba's streaming capabilities for data visualization.
Previous implementations offered limited streaming capabilities and were not suitable for handling very large datasets.
Moreover, although Hecuba's API supported writing data to Apache Kafka streams using both C++ and Python, reading data from these streams was only supported through the Python API.
To overcome this limitation, Hecuba's C++ API has been extended to provide full streaming support, enabling both reading from and writing to Apache Kafka streams.
This enhancement allows C++ based visualization applications to consume simulation data directly from Kafka streams, without relying on intermediate files, thus facilitating the visualization of large-scale simulation data.

Then, we updated the integration of Hecuba with VisIVO so that streamed data can be retrieved directly into memory and processed through the VisIVO Library \cite{becciani2012visivo}. We also extended the experimental evaluation of the ParaView plugin previously introduced in our works by testing its streaming data-access capabilities on larger datasets.

%Moreover, the integration of Hecuba with the ChaNGa has been further enhanced. More specifically, we built a prototype that replaces the functions that store data in files, with others functions that use Hecuba instead, so it stores data in a database, and streams this same data into a stream at the same time.

The main contribution of this paper is the experimental evaluation of these developments. We analyze the behavior of the streaming approach and discuss the results obtained with both VisIVO and the Paraview plugin. These experiments represent a further step towards a complete in-transit pipeline connecting ChaNGa, Hecuba, and the visualization tools.

\section{Related Works}
In-situ visualization is a well-established research area in HPC. The gap between simulation throughput and storage performance has long made it impractical to save every output of a large-scale simulation for later analysis, which has motivated extensive work on analysing and visualizing data during the run, now the dominant workflow in many simulation codes \cite{huebl2023state}. Integrating visualization into existing simulation codes, however, often requires intrusive changes and competes with the simulation for resources.

Following the terminology of \cite{childs2020terminology}, existing solutions differ in how simulation and visualization are integrated and where they run. Tightly coupled approaches embed visualization in the simulation code: data already in memory can be accessed without writing intermediate files, but the simulation must be modified and visualization competes with it for resources. Loosely coupled approaches keep simulation and visualization as separate components that exchange data through files, shared memory or network communication, which is more flexible but introduces the cost of moving data between components. Hybrid solutions seek a compromise, by reducing or filtering data close to the simulation before sending it elsewhere for visualization.

Several visualization frameworks implement these models. VisIt Libsim \cite{libsim} and ParaView Catalyst \cite{catalyst} provide mechanisms to integrate visualization and analysis with running simulations. Ascent \cite{ascent} provides lightweight in-situ analysis targeted at large-scale and many-core HPC systems, using Conduit \cite{conduit} to describe and exchange simulation data in memory. ADIOS2 \cite{adios2} offers a common I/O interface for both file-based storage and producer–consumer streaming; its SST engine transfers data from a simulation directly to one or more analysis applications. Elastic in-transit systems such as Colza \cite{colza} separate simulation and analysis resources while allowing the resources assigned to visualization to change during execution.

These tools demonstrate the benefits of in-situ visualization, notably reduced I/O and faster access to results, but also show that integrating visualization into existing applications is not straightforward, as the simulation code may need modification, and visualization tasks may compete with the simulation for resources.

Our approach explores a different point in this design space. Rather than embedding a specific visualization framework directly into the simulation, Hecuba allows to manage the data and allows other applications to retrieve it. Hecuba combines persistent storage in Apache Cassandra with streaming through Apache Kafka, so that the same data can feed both online visualization and later offline analysis, and applications such as VisIVO and ParaView can consume simulation data without intermediate files.

\section{Data, Tools and Methodology}

\subsection{ChaNGa Cosmological Data}

ChaNGa\footnote{\url{https://github.com/N-BodyShop/changa}} (Charm N-body GrAvity solver) is a parallel code designed for collisionless N-body simulations in astrophysics. It supports both cosmological simulations with periodic boundary conditions in comoving coordinates and simulations of isolated stellar systems, and it models hydrodynamics with the Smoothed Particle Hydrodynamics (SPH) method. Gravity is computed using the Barnes-Hut tree algorithm, using hexadecapole expansion of tree nodes and Ewald summation for periodic forces. For time integration, ChaNGa uses a leapfrog integrator in which each particle evolves with its own individual timestep. ChaNGa stores data using Tipsy, a binary file format used primarily in astrophysical simulations to store snapshot data of N-body systems, it can store three types of particles: gas, dark matter and star. In our experiments, the test datasets contain only dark-matter particles; gas and star particles are absent.

\subsection{Hecuba}

Hecuba\footnote{\url{https://github.com/bsc-dd/hecuba}} is a set of tools and interfaces that implement a simple and efficient access to data stores for big data applications.
\begin{figure}[h]
    \centering
    \includegraphics[width=0.8\linewidth]{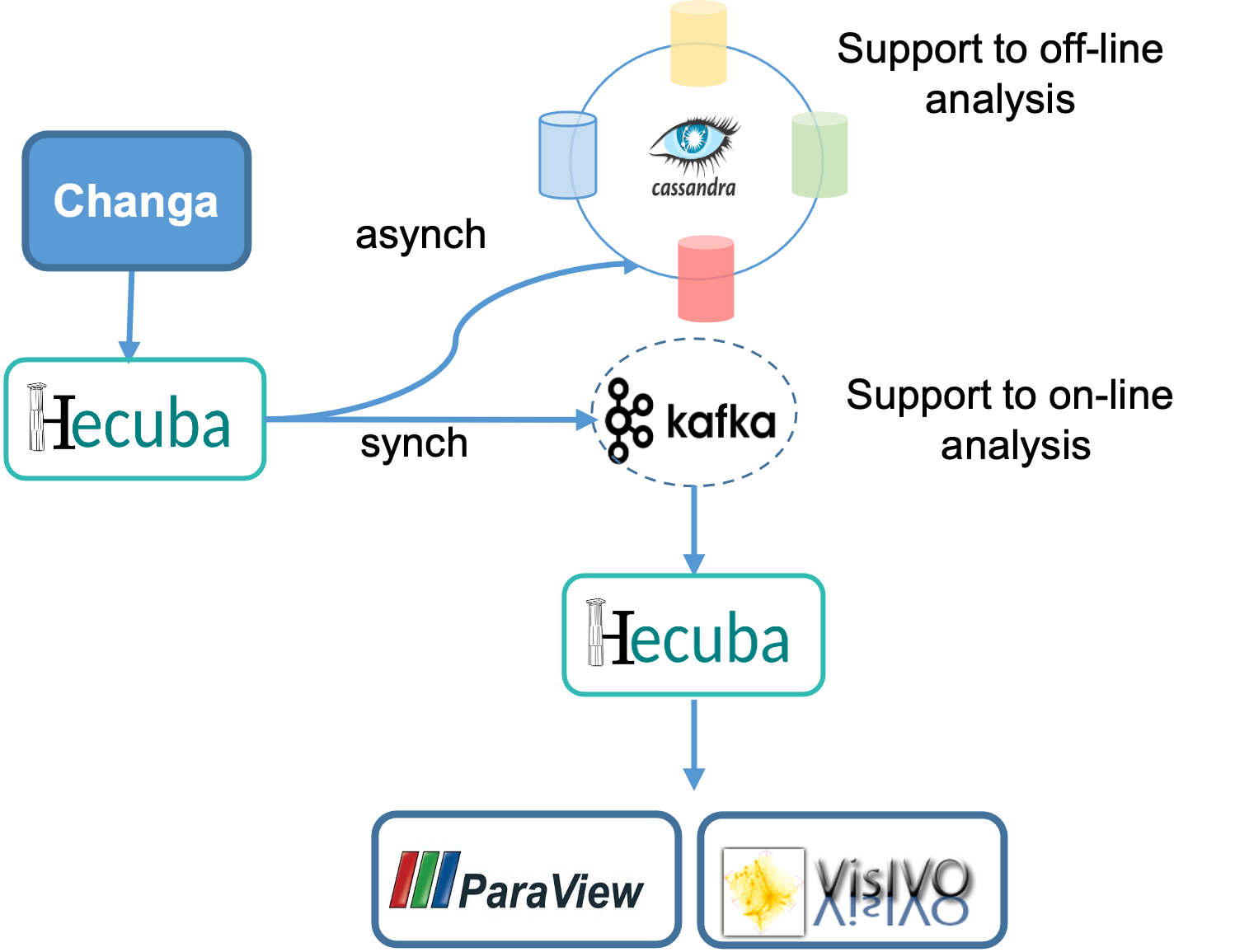}
    \caption{Hecuba architecture implementing an Object Mapper for Apache Cassandra supporting both off-line and on-line ChaNGa data analysis.}
    \label{fig:enter-label}
\end{figure}

Hecuba implements an Object Mapper for Apache Cassandra \cite{CASS10}, allowing programmers to interact with Cassandra and its data as regular in-memory objects. Hecuba provides interfaces for this purpose in both Python and C++. To make the latest simulation data available to visualization applications without waiting for disk writes, we extended Hecuba to implement a Lambda Architecture based on Apache Kafka\footnote{Apache Kafka, \url{https://kafka.apache.org/}}. This approach aims to support both online and offline data processing, enabling simulation data to be visualized as it is generated while also ensuring that it remains available for subsequent analysis after the simulation has finished. Programmers can use the same interface to access the data, wherever it comes from. They only need to modify the class definition of the object to indicate where its data can be stored and loaded: in memory, in storage or coming from a stream.

Lambda architecture is a data-processing structure defined to accelerate online analysis for Big Data applications. Apache Kafka provides a producer-consumer streaming model in which producers publish data to streams and consumers read and process it. Since Kafka producers and consumers are fully decoupled, they can operate independently, allowing visualization applications to consume simulation data while the simulation is running.

In Hecuba's implementation, each persistent object is associated with a dedicated Kafka topic, which also serves as an identifier for the object. Each topic is configured to use a single partition. In the use case considered in this work, most of the streaming workload involves objects with a single producer. Consequently, the streaming process primarily involves transferring data produced by individual processes, rather than coordinating data generation across multiple producers. This organization is consistent with the distribution of simulation data, in which each process generates a distinct subset of the data corresponding to a given timestep.

As part of our future work, we plan to add the option to make the persistence of data optional, therefore enabling a Kappa architecture. So, Hecuba would allow the user to choose what suits its data consumption model.

\subsection{ParaView}

ParaView\footnote{\url{https://www.paraview.org/}} \cite{PVIEW05} is an open source, multi-platform scientific data analysis and visualization tool that allows the analysis and visualization of large datasets.

Specifically, ParaView supports remote and parallel data processing while it enables interactive visualization. This is achieved by establishing a client-server setup, in which a client (typically run in a desktop machine) connects to a server (deployed typically in a supercomputing machine). The client side contributes to the visualization and interaction process and the server side to the data processing and rendering process. In addition, ParaView provides a mechanism for adding new features through plugins. These plugins can be explicitly deployed in the server side of a client-server setup, so they run in conjunction with the rest of the pipeline as normal.

The ParaView plugin developed in our previous work \cite{tuccari2025exascaleinsituvisualizationastronomy} consists of a module that uses the Hecuba interface to retrieve simulation data directly from the stream for visualization. To enable further comparisons during the evaluation, we have extended the plugin with an additional module that allows data to be read from a Tipsy file. Furthermore, we have developed a third module that can be applied after either of the two data acquisition modules to randomly subsample the particles. This module allows users to reduce the total number of particles by a user-defined factor before displaying them on the screen, facilitating the visualization of massive datasets while retaining a representative subset of the simulation data.

\subsection{VisIVO}
\begin{figure}[h]
    \centering
    \includegraphics[width=0.9\linewidth]{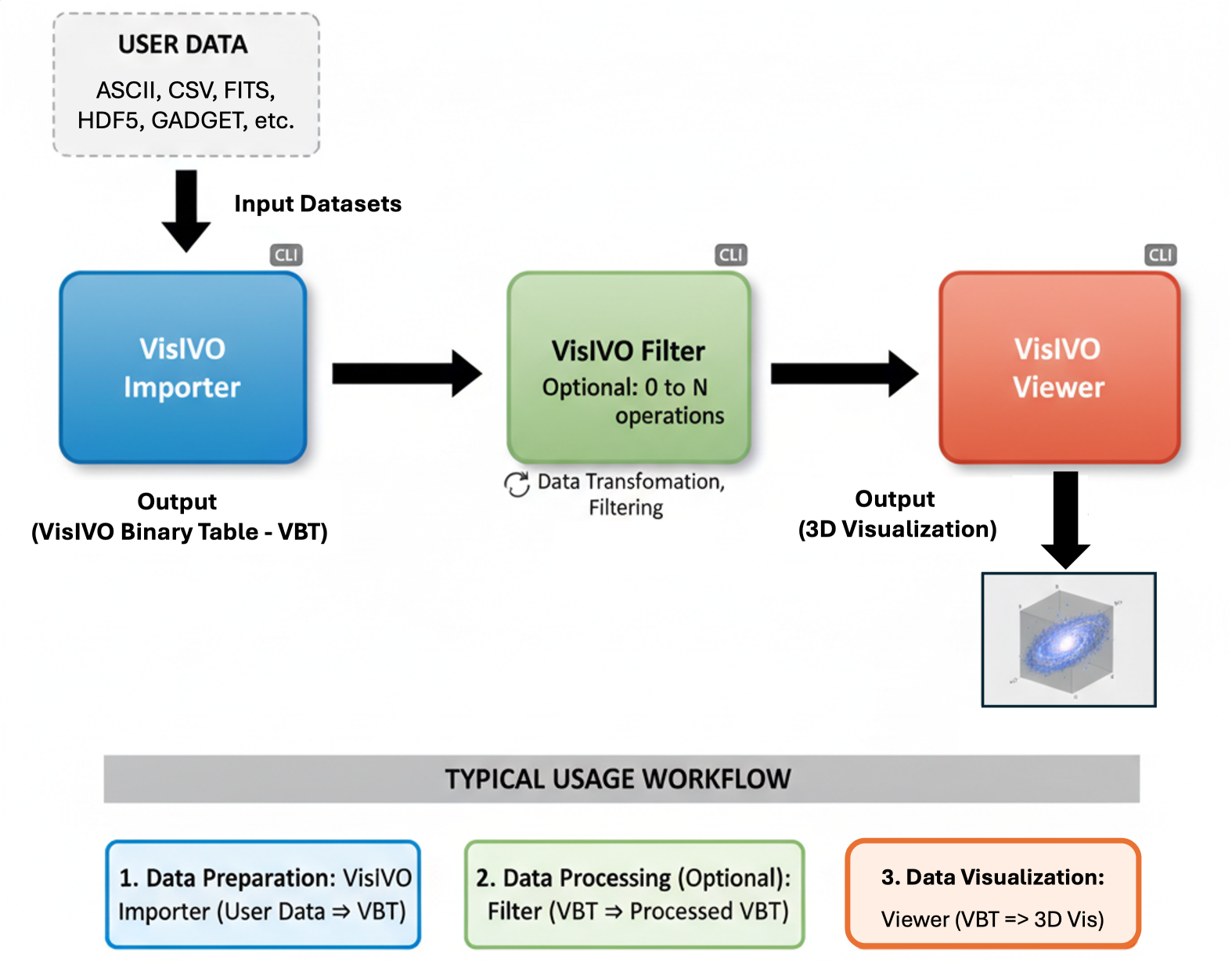}
    \caption{Typical visualization pipeline of VisIVO Server consisting of the application of the three main modules.}
    \label{fig:visivo-workflow}
\end{figure}

VisIVO is a suite of tools for exploring and analysing astronomical datasets \cite{sciacca2015integrated}. In particular, VisIVO Server\footnote{\url{https://github.com/VisIVOLab/VisIVOServer}} is a modular command-line toolkit for building, filtering, viewing and managing large particle datasets. The three main VisIVO Server modules are: VisIVO Importer, VisIVO Filter, and VisIVO Viewer. VisIVO uses an efficient internal format, the VisIVO Binary Table (VBT), which represents data either as a list of particles or as a volume. The VisIVOViewer module use the Visualization Toolkit (VTK) as its underlying graphical library for high-performance 3D rendering and data processing. Our current work aims to evolve VisIVO to exploit the capabilities of exascale computing infrastructures. 
A typical visualization pipeline performed using VisIVO Server modules is shown in figure \ref{fig:visivo-workflow}.

In a previous work \cite{ADASS2024}, we integrated Hecuba into VisIVO Server, allowing VisIVO to interact with a highly distributed database or to use Hecuba's streaming capabilities for in-situ visualization. We then introduced in-memory data structures in VisIVO to remove its reliance on files \cite{tuccari2025exascaleinsituvisualizationastronomy}, so tables are kept in memory instead of being written as VBT files, and the tables produced by the importer are handed directly to the viewer.

Following the completion of streaming support in Hecuba’s C++ API, we updated the VisIVO Hecuba Importer so that VisIVO can retrieve simulation data directly from a Kafka stream rather than only from Cassandra. We validated the integration end to end, from a custom data producer to in-memory visualization, which allows the comparison between streaming-based and file-based data access presented in Section \ref{sec:visivo-results}.

\section{Results}
% Here we can discuss the developments performed so far and include a figure on the available tipsy file(s)

\subsection{Experimental environment and Test Datasets}
The experiments were carried out on MareNostrum 5\footnote{\url{https://www.bsc.es/marenostrum/marenostrum-5}}, a pre-exascale EuroHPC supercomputer hosted at the Barcelona Supercomputing Center, with a peak computational power of 314 PFlops. Our work was executed on a node of the General Purpose Partition (GPP)\footnote{The GPP comprises 6,408 compute nodes.}, based on 4th-generation Intel Xeon Scalable processors (Sapphire Rapids). Each  node has 2$\times$ Intel Xeon Platinum 8480+ (56 cores each, 112 cores per node) and 256 GB of DDR5 main memory. Nodes are interconnected by an InfiniBand NDR200 network, and the system provides 248 PB of storage with an aggregated bandwidth of 1.2 TB/s for writes and 1.6 TB/s for reads.

%Details on Configuration
The initial procedure and the basis for the setup were the same in all experiments.
The most notable feature of the environment is that a single computational node was reserved.
Although Hecuba\footnote{Hecuba used version for testing: v2.1.3 (commit 9b1728c)} allows for the establishment of a distributed environment, we wanted to keep these initial experiments simple.

All the required tools have been deployed on this single node. That is, for the operation of Hecuba: Apache Cassandra\footnote{Apache Cassandra used version for testing: v4.0} and Apache Kafka\footnote{Apache Kafka used version for testing: v2.13}. In the experiments presented in the following sections, the Hecuba objects are configured to persist their data in Cassandra while simultaneously streaming it through Apache Kafka. One of Hecuba's main objectives is to support both data persistence and streaming of the same data while introducing minimal overhead, thereby enabling data storage and online analysis to coexist efficiently without significantly affecting the overall performance of the application.

In addition, the applications responsible for processing the data have also been run on this same node.
The first application is the producer, which reads data from the Tipsy files and, transmits it as a stream using the Hecuba API. The visualizer then reads this data from the stream and processes it for display.

%Details on test datasets
In each experiment, Tipsy files containing only dark particles (with 50, 100, and 150 million particles) were used. The file sizes were 1.8 GB, 3.6 GB, and 5.4 GB, respectively. These files were generated using the test-data tools distributed with ChaNGa.
Each experiment was executed 10 times, and the results reported in this section correspond to the average of these runs.

\subsection{VisIVO Results}
\label{sec:visivo-results}

In our previous works \cite{HPV25,tuccari2025exascaleinsituvisualizationastronomy}, we developed a prototype VisIVO Importer that uses Hecuba's API to retrieve the simulation data from a distributed database, and a visualization pipeline using the updated VisIVO library with a in-memory data structure to avoid reliance on storage. For this work, we updated the importer to consume data from a Kafka stream through Hecuba's C++ API, following the completion of its streaming support.

The resulting pipeline has two steps. In the first, the Hecuba Importer reads the particle data as Hecuba StorageNumpy objects and copies each block into the columns of a separate in-memory table for each particle type (gas, dark matter, star). In the second, the VisIVO Viewer obtains these tables through the VisIVO Library and renders the dark-matter particles with the Points viewer. The in-memory tables and Hecuba's streaming support are reused components, and the new one is the Hecuba Importer. We validated the pipeline on the three Tipsy files described above.

We then compared the importer step with a file-based baseline in which the standard VisIVO Importer, an alternative to the Hecuba Importer for the same step, reads the Tipsy file from disk and writes it as a VBT file on the MareNostrum 5 parallel file system, accessed from a single compute node. In the streaming case, producer, Kafka, Cassandra and visualizer run on the same node. Each measurement was repeated 10 times, and we report mean and standard deviation.

\begin{table}[!h]
    \centering
    \begin{tabular}{c|c|c|c|c|c}
        \textbf{\# of particles} & \textbf{File-based} & \textbf{St. Dev.} &	\textbf{Hecuba Streaming} & \textbf{Hecuba St. Dev.} & \textbf{Performance Gain} \\
        \hline
50E+06  &   12.47 s & 0.6839 & 8.328 s	& 0.5482 & 33.2\%\\
100E+06 &	24.19 s & 0.1782 & 15.378 s & 1.042 & 36.4\%\\
150E+06 &   36.47 s & 0.4169 & 23.939 s & 1.072 & 34.3\%\\
    \end{tabular}
    \caption{VisIVO Importer execution time comparison of file-based approach to the streaming of data through Hecuba.}
    \label{tab:visivoperf}
\end{table}

The results in Table \ref{tab:visivoperf} show that retrieving the data through Hecuba streaming reduces the import time by 34.7\% on average over the tested datasets, with a maximum of 36.4\% for 100 million particles, and the gain remains roughly constant as the dataset grows.

\subsection{ParaView plugin Results}
%Regarding ParaView, we have implemented a Python plugin in which the user is able to request the desired data to read from the stream, browse through all the different timesteps of the simulation and visualize them in the view window as shown in Figure \ref{fig:hecuba-plugin}.
%The goal is for the simulator to be able to run on the same infrastructure as the plugin or on a different one. Hecuba's interface allows data to be visualized as it is received without user intervention.
%To test the plugin, we implemented a small code that acts as a data generator, as a producer. The generated data is the result of a previous ChaNGa simulation, stored in Tipsy format files. Our producer reads these files and uses Hecuba's interface to send them to our ParaView plugin via stream.

\begin{figure}[ht]
    \centering
    \includegraphics[width=\linewidth]{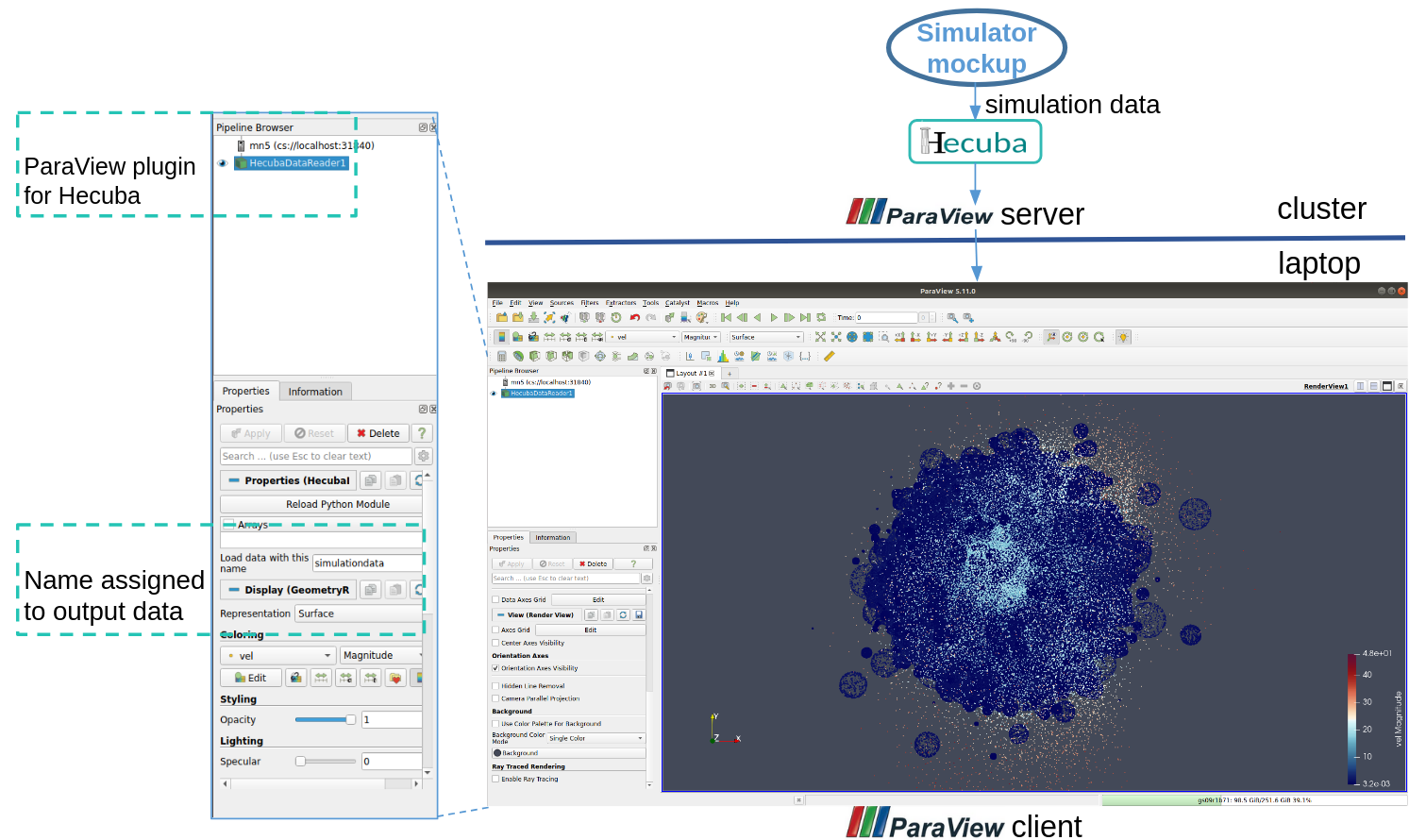}
    \caption{ParaView application window with the plugin with Hecuba integrated that supports in situ analysis.}
    \label{fig:hecuba-plugin}
\end{figure}

With our plugin and ParaView, the user is able to read data from a stream generated by a running simulation, see Figure \ref{fig:hecuba-plugin}.
However, to compare performance, we have implemented two components. The first one is a program that reads from a Tipsy file and writes its data to a stream using Hecuba. This allows us to speed up the writing process so that we do not have to deploy simulations to verify data reading from ParaView.
Secondly, we have extended our plugin so that it also has the option to read directly from a Tipsy file. This feature allows us to compare timings when reading whether from a stream or from a file.

%CHANGED: 18/09/2025
Thanks to this setup, we have performed some evaluations using the same three Tipsy files from the previous executions, again on MareNostrum 5.
As seen in Table \ref{tab:paraviewperf}, Hecuba offers better performance than if ParaView had to read and manipulate the Tipsy files, yielding a performance gain of 81\% on average.
%CHANGED: 18/09/2025

\begin{table}[!h]
    \centering
    \begin{tabular}{c|c|c|c|c|c}
        \textbf{\# of particles} & \textbf{File-based} & \textbf{St. Dev.} &	\textbf{Hecuba streaming} & \textbf{Hecuba St. Dev.} &	\textbf{Performance Gain}\\
        \hline
50E+06 &	57.01 s & 0.4541 & 11.02 s & 0.2445 & 80.67\%\\
100E+06 &	114.76 s & 1.163 & 21.60 s & 0.6374 & 81.17\%\\
150E+06 &	173.50 s & 4.471 & 32.31 s & 0.2529 & 81.38\%\\
    \end{tabular}
    \caption{ParaView execution time comparison of a pipeline using both the classic file-based approach and the Hecuba streaming approach.}
    \label{tab:paraviewperf}
\end{table}

The larger performance gain observed with ParaView compared with VisIVO can be explained by differences in the processing steps included in the two measurements. In the ParaView file-based approach, the measured time includes reading the Tipsy file and converting its data into NumPy arrays, which represents a significant part of the processing time. With Hecuba streaming, the data received by the plugin are already available as NumPy arrays and can be directly passed to VTK. This additional conversion overhead in the file-based approach contributes to the larger performance gain observed for ParaView.

As part of our next steps, we plan to do a more exhaustive evaluation using more input data sizes. 

\subsection{Discussion: Costs and Limitations}
Several costs should be kept in mind when interpreting these results. First, in the current experiments the producer still reads the Tipsy file from disk before publishing it to Kafka: the reported gains measure the benefit on the consumer side, where visualization tools receive data already in memory, rather than an end-to-end reduction of I/O. In a production run, the producer would be ChaNGa itself, and the file read would disappear entirely. 

Second, in the VisIVO case the file-based baseline also writes a VBT file, which the in-memory streaming path avoids; this is an intended advantage of the design but contributes to the measured gain. However, this approach introduces a trade-off in terms of memory consumption. While the traditional file-based importer processes data in chunks, the current streaming implementation maintains the entire imported snapshot in memory for subsequent visualization. Consequently, the maximum dataset size is limited by the available memory, and additional overhead may arise from temporary buffers and data copies during importing.

Third, the approach requires deploying and operating Cassandra and Kafka services alongside the simulation, which uses memory and cores; in our single-node setup, these services shared the node with the producer and the visualization application. Finally, streamed data is also persisted in Cassandra, which inevitably adds overhead, although not significant.
%As a next step, we plan a more exhaustive evaluation covering a wider range of dataset sizes, distributed deployments across multiple nodes, and end-to-end measurements with ChaNGa as the producer.

\section{Conclusions and future work}

In-situ approaches provide a promising way to reduce the impact of I/O operations in large-scale simulation workflows by allowing data to be analyzed and visualized as they are generated. This is particularly relevant for Astronomy and Cosmology applications, where simulation outputs can rapidly become too large to handle efficiently using traditional file-based workflows.

In this work, we extended our previous developments based on the Hecuba toolset. With the completion of streaming support in Hecuba’s C++ API, VisIVO pipelines can now receive simulation data through Apache Kafka and visualize them directly, without going through storage, and the ParaView plugin can consume the same streams for interactive visualization. Preliminary results on MareNostrum 5 show that streaming reduces data-access and import times with respect to the corresponding file-based workflows by up to 36.4\% for VisIVO and by about 81\% for ParaView, with gains that remain stable as the dataset grows from 50 to 150 million particles. Also the added overhead for stream and persist the same data has not been noticeable enough during the experiments, and the goal of this coexistence without significant costs has been met.

Future work will focus on integrating Hecuba into ChaNGa itself and using it as the data producer for end-to-end measurements, on evaluating larger datasets and multi-node deployments, specify the overhead introduced by Hecuba compared to when it is not used, and on extending in-memory data handling to the VisIVO Filter module to support more complex workflows.

%For the Hecuba and ChaNGa integration, it is still in development for some refinement and there is still room for improvement.
%As of now, early measurements show that the writing process of the simulation does not suffer, but there is the need for an exhaustive performance evaluation in the near future.
%On the other side, when we read the data generated by the ChaNGa simulator (Tipsy files), we see that the results in ParaView using Hecuba are better.
%Thanks to its capabilities, we continue to store the results in a database and stream this same data, enabling fast retrieval.

\begin{acknowledgments}
  This work has received funding from the European High Performance Computing Joint Undertaking (JU) and Belgium, Czech Republic, France, Germany, Greece, Italy, Norway, and Spain under grant agreement No 101093441 (SPACE).
\end{acknowledgments}

%% The declaration on generative AI comes in effect
%% https://ceur-ws.org/GenAI/Policy.html
\section*{Declaration on Generative AI}
During the preparation of this work, the author(s) used GPT-5 and Claude in order to: Grammar and spelling check, Paraphrase and reword. After using these tools, the authors reviewed and edited the content as needed and take full responsibility for the publication’s content.

%%
%% Define the bibliography file to be used
\bibliography{biblio}

\end{document}